\documentclass[final,3p,times]{elsarticle}
\usepackage{amsmath,amssymb,bm}
\usepackage{float}
\usepackage[hidelinks]{hyperref}
\journal{Journal of Subatomic Particles and Cosmology}
\graphicspath{{./Figs_xqcd/}}
\usepackage{xcolor}
\usepackage[normalem]{ulem}
\newcommand{\Tr}{\operatorname{Tr}}
\newcommand{\dd}{\mathrm d}

\begin{document}
\begin{frontmatter}
\title{Color Randomization of \texorpdfstring{$c\bar c$}{c-cbar} System by Strong Color Fields in Relativistic Heavy-Ion Collisions}
\author[zju,rcnp]{Koichi Hattori}
\author[yonsei]{Su Houng Lee}
\author[zju]{Hidefumi Matsuda}
\author[zju]{In Woo Park}
\affiliation[zju]{organization={Zhejiang Institute of Modern Physics, Department of Physics, Zhejiang University},city={Hangzhou},postcode={310027},country={China}}
\affiliation[rcnp]{organization={Research Center for Nuclear Physics, Osaka University},addressline={10-1 Mihogaoka},city={Ibaraki},postcode={567-0047},state={Osaka},country={Japan}}
\affiliation[yonsei]{organization={Department of Physics and Institute of Physics and Applied Physics, Yonsei University},city={Seoul},postcode={03722}, country={Republic of Korea}}
\begin{abstract}
We consider a $c\bar c$ pair propagating in the glasma medium produced in $pA$ collisions at $\sqrt{s_{NN}}=5.02\,\mathrm{TeV}$ and examine the transition probabilities from a color-singlet state to a color-octet state 
through interaction with the medium. 
The density matrix of the pair is evolved to the second order in the Dyson series
as an approximation for short times. The calculation shows that scattering off the background
glasma fields induces a transition of the $c\bar c$ pair from
the color-singlet state to a color-octet state.
\end{abstract}
\end{frontmatter}

\section{Introduction}
In relativistic heavy-ion collisions, the glasma is expected to appear as a nonequilibrium state of strong gluon fields at the earliest stage of the collision. The glasma evolves and thermalizes according to its intrinsic dynamics, and is thought to transition into the quark--gluon plasma (QGP). Identifying experimental signatures of the pre-equilibrium glasma stage is therefore
a key step in testing this QGP formation scenario.
However, the glasma is a primordial transient state that exists
only in the earliest instants of the collision. By the time the system evolves into the final-state particles that are actually measured, the glasma's signal is obscured by the subsequent dynamics.

Directly extracting its imprint from experimental observables remains an open task.
Hard probes provide a promising way to experimentally access properties of the glasma. Since some of these probes are promptly created in
an early stage of the collision and interact with the primordial medium, they may retain the imprint of the glasma. Indeed, it has recently been suggested that open-heavy-flavor angular correlations are strongly sensitive to the pre-equilibrium glasma stage~\cite{Avramescu:2024xts}. Charmonium is another representative hard probe. Small collision systems, such as proton--nucleus ($pA$) collisions, serve as a suitable setting for probing the glasma: their smaller size and lifetime may relatively suppress the late-time medium effects,
facilitating the extraction of early-time physics. The quarkonium dynamics in the glasma stage of $pA$ collisions has recently been addressed by Oliva, Parisi, Greco, and Ruggieri~\cite{Oliva:2024Melting}, in which the melting of $c\bar c$ and $b\bar b$ pairs is studied by solving Wong's equations for heavy quarks coupled to an evolving SU(3) glasma background. While the classical color charges of a pair initially have the singlet orientation, 
interactions with the background glasma fields give rise to a relative color rotation within the semi-classical time evolution. The authors showed a rapid decrease of the color-singlet probability. 

In this work, we study quantum dynamic time evolution of the color-singlet probability in the glasma with the density-matrix formalism.  Focusing on the early-time evolution, we evaluate the density matrix to the second order in the Dyson series and examine how an initially color-singlet charmonium state undergoes color randomization through scattering with the background gluon fields. A detailed account of the formalism and numerical analysis will be presented in a forthcoming full-length paper.
Sections~\ref{sec:evolution} and \ref{sec:glasma} summarize how the density matrix of a $c\bar c$ pair in the glasma is calculated to the second order in the Dyson series to determine the color-singlet probability. 

\section{Initial state and density-matrix evolution}
\label{sec:evolution}
We consider an initial state that models a color-singlet charmonium ground state. Its density matrix factorizes into a center-of-mass part, a relative-motion part, a spin part, and a color part:
\begin{align}
D_0=|\phi\rangle\langle\phi|\otimes|\Phi\rangle\langle\Phi| \otimes\frac{1_{\mathrm{spin}}}{4}\otimes\Pi_s\ .
 \label{eq:initial}
\end{align}
The color part is a pure singlet state, described by the projector
$\Pi_s=|s\rangle\langle s|$, where
$|s\rangle=N_c^{-1/2}\sum_{\alpha=1}^{N_c}|\alpha\bar\alpha\rangle$
and $\alpha$ is the fundamental color index.
The spin part is taken to be unpolarized and proportional to the identity operator in the quark and antiquark spin spaces. The center-of-mass part $|\Phi\rangle\langle\Phi|$ describes a state
at rest, with the momentum-space wave function
$|\langle\bm P|\Phi\rangle|^2\propto\delta^{(3)}(\bm P)$. The relative-motion wave function is given by the Gaussian $1S$-like approximation
\begin{align}
 \phi(\bm p)=(8\pi\Delta^2)^{3/4}e^{-\Delta^2\bm p^2}\ .
 \label{eq:wave}
\end{align}
Its width $\Delta$ is determined by minimizing the energy in the
Cornell potential, with the potential parameters and the charm-quark
mass $m_Q=1.78\,\mathrm{GeV}$ taken from Ref.~\cite{Kawanai:2015tga}.
This gives $\Delta=1.01\,\mathrm{GeV}^{-1}$.

We describe the time evolution of the quark--antiquark density matrix
in the glasma using the interaction picture.
The interaction between the heavy-quark field $\psi$ and the classical
background gluon field $A_\mu^a$ is given by the QCD interaction Hamiltonian
\begin{align}
 H_I(t)
 =-g\int\dd^3x\,
 \bar\psi(t,\bm x)\gamma^\mu T^a
 A_\mu^a(t,\bm x)\psi(t,\bm x)\ ,
 \label{eq:interaction_hamiltonian}
\end{align}
where $g$ is the QCD coupling and $T^a$ are the generators
in the fundamental representation. This interaction includes quark and antiquark scattering in the background field as well as pair creation and annihilation,
\begin{align}
H_I=H_I^{\mathrm{scat}}+H_I^{\mathrm{pair}}\ .
\end{align}
Only $H_I^{\mathrm{scat}}$ is retained in the present calculation.
The density matrix $D(t)$ obeys the von Neumann equation
$\dd D/\dd t=-i[H_I^{\mathrm{scat}},D]$. Expanding the formal solution to the second order in the Dyson series gives
\begin{align}
 D(t)\simeq {}D_0
 -i\int_0^t\dd t_1\,[H_I^{\mathrm{scat}}(t_1),D_0]-\int_0^t\dd t_1\int_0^{t_1}\dd t_2\,
 [H_I^{\mathrm{scat}}(t_1),[H_I^{\mathrm{scat}}(t_2),D_0]]\ .
 \label{eq:dyson_unaveraged}
\end{align}
The background average, denoted by $\langle\cdots\rangle_A$, is then taken over the glasma field configurations. The averaged density matrix is denoted by $\overline D(t)=\langle D(t)\rangle_A$.
The initial density matrix is assumed to be independent of the background,
and averages of products of an odd number of background fields vanish in the dilute--dense approximation adopted in Sec.~\ref{sec:glasma}. The first-order term therefore vanishes after averaging,
\begin{align}
 \overline D(t)\simeq D_0
 -\int_0^t\dd t_1\int_0^{t_1}\dd t_2\,
 \big\langle[H_I^{\mathrm{scat}}(t_1),[H_I^{\mathrm{scat}}(t_2),D_0]]\big\rangle_A\ .
 \label{eq:dyson}
\end{align}

We evaluate the second-order term in Eq.~\eqref{eq:dyson} by separating the glasma correlators from the quark and antiquark matrix elements. The interaction kernel is defined by $W_{ab}(t)=\langle a|H_I^{\mathrm{scat}}(t)|b\rangle$, where $a,b$ label the momenta, spins, and colors of both particles. Expanding the double commutator and inserting complete pair states gives
\begin{align}
 \langle a|\big\langle[H_I^{\mathrm{scat}}(t_1),[H_I^{\mathrm{scat}}(t_2),D_0]]\big\rangle_A|b\rangle
 &=\sum_{c,d}\Big[
 \langle W_{ac}(t_1)W_{cd}(t_2)\rangle_A(D_0)_{db}
 -\langle W_{ac}(t_1)W_{db}(t_2)\rangle_A(D_0)_{cd}
 \nonumber\\
 &\qquad
 -\langle W_{ac}(t_2)W_{db}(t_1)\rangle_A(D_0)_{cd}
 +(D_0)_{ac}\langle W_{cd}(t_2)W_{db}(t_1)\rangle_A
 \Big]\ ,
\label{eq:double_commutator_kernels}
\end{align}
where $(D_0)_{ab}=\langle a|D_0|b\rangle$, and $\sum_{c,d}$ denotes sums over the spin and color indices and integrals
over the momenta of both the quark and antiquark. Thus, the medium input needed for Eq.~\eqref{eq:dyson} is contained in products of the form $\langle W_{ab}(t_1)W_{cd}(t_2)\rangle_A$.
The kernel decomposes as $W=W^{(Q)}+W^{(\bar Q)}$. The quark and antiquark interaction kernels can be written as
\begin{align}
 W_{ab}^{(X)}(t)=-g\,\mathcal J_{X;ab}^{A\mu}(t)
 \widetilde A_\mu^A(t,\bm q_{X;ab})\ ,
 \qquad \bm q_{X;ab}=\bm k_{X,a}-\bm k_{X,b}\ ,\quad X=Q,\bar Q\ .
 \label{eq:W_factorized}
\end{align}
The quark and antiquark currents enter through
\begin{align}
 \mathcal J_{Q;ab}^{A\mu}(t)&=
 \frac{\bar u_{s_a}(k_{Q,a})\gamma^\mu u_{s_b}(k_{Q,b})}
 {\sqrt{2E_{Q,a}\,2E_{Q,b}}}
 (T^A)_{\alpha_a\alpha_b}
 e^{i(E_{Q,a}-E_{Q,b})t}\times(2\pi)^3\delta^{(3)}(\bm k_{\bar Q,a}-\bm k_{\bar Q,b})
 \delta_{\tilde s_a\tilde s_b}\delta_{\beta_a\beta_b}\ ,\nonumber\\
 \mathcal J_{\bar Q;ab}^{A\mu}(t)&=
 \frac{\bar v_{\tilde s_b}(k_{\bar Q,b})\gamma^\mu v_{\tilde s_a}(k_{\bar Q,a})}
 {\sqrt{2E_{\bar Q,a}\,2E_{\bar Q,b}}}
 (\bar T^A)_{\beta_a\beta_b}
 e^{i(E_{\bar Q,a}-E_{\bar Q,b})t}\times(2\pi)^3\delta^{(3)}(\bm k_{Q,a}-\bm k_{Q,b})
 \delta_{s_a s_b}\delta_{\alpha_a\alpha_b}\ .
 \label{eq:current_factors}
\end{align}
Here $E_{X,a}=\sqrt{\bm k_{X,a}^2+m_Q^2}$ and $\bar T^A=-(T^A)^T$. The spinors $u$ and $v$ are the positive- and negative-energy solutions
of the free Dirac equation, respectively.
The delta functions come from the spectator particle, which does not
participate in the interaction.
The averaged product of interaction kernels then factorizes as
\begin{align}
 \big\langle W_{ab}(t_1)W_{cd}(t_2)\big\rangle_A
 =\sum_{X,Y=Q,\bar Q}\sum_{A,B,\mu,\nu}
 \mathcal J_{X;ab}^{A\mu}(t_1)\mathcal J_{Y;cd}^{B\nu}(t_2)
 \mathcal G_{\mu\nu}^{AB}(\bm q_{X;ab},\bm q_{Y;cd};t_1,t_2)\ .
 \label{eq:WW_factorized}
\end{align}
Here, $\mathcal G_{\mu\nu}^{AB}$ is the glasma two-point correlator defined by
\begin{align}
 g^2\big\langle\widetilde A_\mu^A(t_1,\bm q)
 \widetilde A_\nu^B(t_2,\widetilde{\bm q})\big\rangle_A
 =\mathcal G_{\mu\nu}^{AB}(\bm q,\widetilde{\bm q};t_1,t_2)\ .
 \label{eq:glasma_definition}
\end{align}

\section{Glasma correlator}
\label{sec:glasma}
We consider a boost-invariant proton--nucleus collision in the leading-order dilute--dense approximation~\cite{Dumitru:2001ux}. This expansion exploits the smaller color-charge scale of the proton compared with that of the nucleus. Following the construction of Ref.~\cite{Li:2021cla}, the projectile field is retained only to leading order in its color source, whereas the dependence on the target source is resummed to all orders through a target Wilson line.
We evaluate the initial two-point correlators by averaging over the projectile and target color sources in the McLerran--Venu\-gopalan (MV) model~\cite{McLerran:1993ni}. The projectile and target sources are assumed to be statistically independent. At the leading order, each initial field contains one projectile source and one target adjoint Wilson line. Its two-point function therefore factorizes into a projectile source correlator and an adjoint Wilson-line dipole. The homogeneous dilute projectile is described by a Gaussian source ensemble. For the dense target, the adjoint Wilson-line dipole is evaluated using the Gaussian Wilson-line averaging method by Fukushima and Hidaka~\cite{Fukushima:2007dy}.
We evolve the initial glasma fields with the linearized classical
Yang--Mills equations to obtain the unequal-time correlators.
For boost-invariant fields in the Fock--Schwinger gauge $A^\tau=0$, with the residual gauge freedom fixed by the Coulomb gauge condition $\partial_iA^i=0$ in the transverse plane, these equations
decouple into independent equations for the transverse and
longitudinal components. Their solutions involve the Bessel functions $J_0$ and $J_1$,
respectively.

We use these results to evaluate the glasma correlator at the midrapidity $\eta=0$. Here, the proper time coincides with the Minkowski time, $\tau=t$, and the Fock--Schwinger gauge condition gives $A^0=0$ and $A^z=tA^\eta$. In the local midrapidity description, the glasma correlator defined in Eq.~\eqref{eq:glasma_definition} is given by
\begin{align}
 \mathcal G_{\mu\nu}^{AB}(\bm q,\widetilde{\bm q};t_1,t_2)
 &=\delta^{AB}(2\pi)^4\delta^{(2)}(\bm q_\perp+\widetilde{\bm q}_\perp)
\delta(q_z)\delta(\widetilde q_z)
\nonumber\\
&\qquad
\times
 \begin{cases}
\displaystyle\left(\delta_{ij}-\frac{q_iq_j}{q_\perp^2}\right)
 C_T(q_\perp)J_0(q_\perp t_1)J_0(q_\perp t_2)\ ,&\mu=i,\ \nu=j\ ,\\[6pt]
 \displaystyle\frac{4C_\eta(q_\perp)}{q_\perp^2}
 J_1(q_\perp t_1)J_1(q_\perp t_2)\ ,&\mu=\nu=z\ ,\\[6pt]
 0\ ,&\text{otherwise}\ ,
 \end{cases}
 \label{eq:reduced_correlator}
\end{align}
where $i,j$ are transverse indices, $q_\perp=|\bm q_\perp|$, and $z$ is the beam direction. The scalar functions evaluated using the MV model are
\begin{align}
 C_T(q_\perp)
 &=\frac{(g^2\mu_P)^2}{4}\int_0^\infty r\,\dd r\,S_A(r)
 \Big[2K_0(mr)J_0(q_\perp r)-mrK_1(mr)\big(J_0(q_\perp r)+J_2(q_\perp r)\big)\Big]\ ,
 \label{eq:CT}\\
 C_\eta(q_\perp)
&=\frac{\kappa_A(g^2\mu_P)^2}{16\pi}
 \int_0^\infty r\,\dd r\,J_0(q_\perp r)S_A(r) \Bigg[2K_0^2(mr)-2mrK_0(mr)K_1(mr)\nonumber\\
&\qquad\qquad\qquad+m^2r^2K_1^2(mr)
 +\frac{\kappa_A r^2}{2\pi}K_0^2(mr)
 \big(mrK_1(mr)-K_0(mr)\big)\Bigg]\ .
 \label{eq:Ceta}
\end{align}
Here, the target adjoint Wilson-line dipole is
\begin{align}
 S_A(r)&=\exp\!\left[-\frac{N_c(g^2\bar\mu_A)^2}{4\pi m^2}
 \big(1-mrK_1(mr)\big)\right]\ ,
 &\kappa_A&=\frac{N_c(g^2\bar\mu_A)^2}{2}\ .
 \label{eq:target_dipole}
\end{align}
The parameters $\mu_P^2$ and $\bar\mu_A^2$ characterize the
color-charge densities of the projectile and target, respectively. The parameter $m$ serves as an infrared regulator. The functions $K_n$ are modified Bessel functions of the second kind. 

\section{Numerical results}
\label{sec:results}
We consider proton--lead collisions at $\sqrt{s_{NN}}=5.02\,\mathrm{TeV}$ in the nucleon--nucleon center-of-mass frame. In the present simplified model, the MV source parameters are identified with the corresponding saturation scales. The baseline parameters are $g^2\mu_P=0.825\,\mathrm{GeV}$ and $g^2\bar\mu_A=1.80\,\mathrm{GeV}$, with the infrared regulator $m=0.2\,\mathrm{GeV}$.
The singlet probability $P_s(t)$ and the octet probability $P_o(t)$ 
as its complement are defined by
\begin{align}
P_s(t)\equiv \Tr\!\left[(1_{\mathrm{mom}}\otimes1_{\mathrm{spin}}\otimes\Pi_s)
 \overline D(t)\right]\ ,\qquad P_o(t)\equiv 1-P_s(t)\ , \label{eq:singlet_probability}
\end{align}
where the trace includes all final momenta and spins.

\begin{figure}[H]
 \centering
 \includegraphics[scale=0.5]{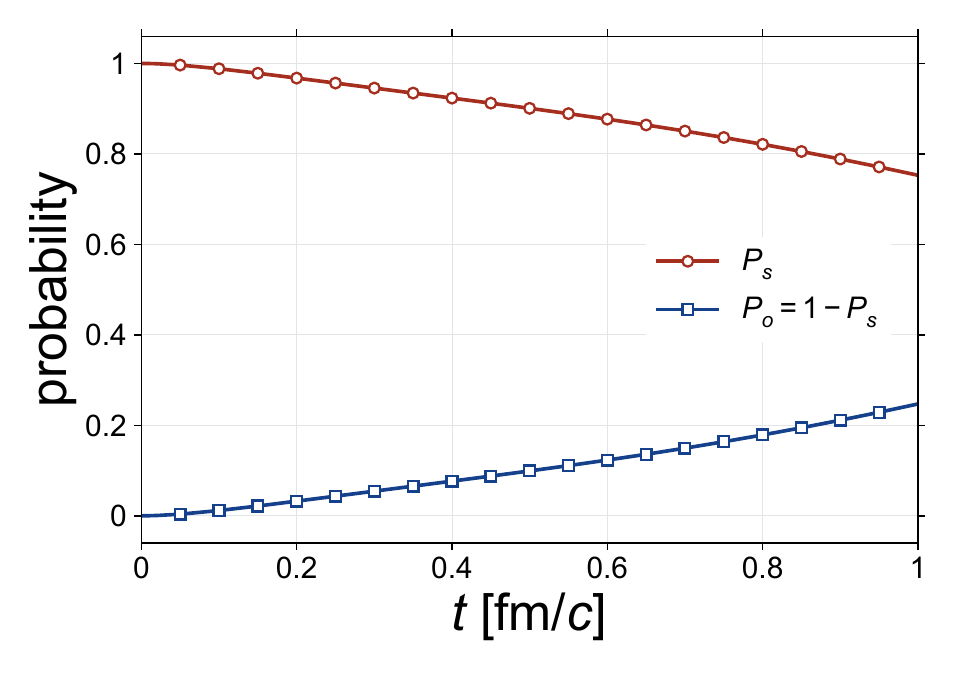}
 \caption{Evolution of the singlet and octet probabilities of an initially singlet $c\bar c$ pair.}
 \label{fig:prob}
\end{figure}
Figure~\ref{fig:prob} shows the time evolution of the singlet probability $P_s(t)$ and the octet probability $P_o(t)$. The initial pure color-singlet state has $P_s(0)=1$, and $P_o(0)=0$. As time evolves, the singlet probability decreases, while the octet probability increases accordingly. As discussed in the next paragraph, the second-order calculation corresponds to an early-time approximation, and is expected to be reliable up to times of the order of the inverse saturation scale, which is about $0.1$ to $0.2\,\mathrm{fm}/c$ for the present parameters. The results are, nevertheless, shown up to about $1\,\mathrm{fm}/c$ for reference. The singlet suppression is smaller than that from the semiclassical framework in the prior work~\cite{Oliva:2024Melting}. However, the two calculations differ in several points in their set-ups other than the quantum or semiclassical treatment, and the origin of the difference found in the singlet suppression remains to be clarified.

The second-order Dyson expansion is intended for the early-time
evolution.
At fixed momenta, $J_0(q_\perp t)\sim 1$ and
$2J_1(q_\perp t)/q_\perp\sim t$ in the linearized field evolution.
Including the $n_T+n_L$ time integrations, a term with $n_T$
transverse and $n_L$ longitudinal field insertions can therefore
first contribute at order $t^{n_T+2n_L}$.
The present calculation includes the complete, ultraviolet-finite
leading $t^2$ contribution, but only part of the $t^4$ contributions,
since four transverse field insertions are omitted.
The momentum integrals for the coefficients of the time expansion
become ultraviolet sensitive starting at $t^4$.
Keeping the Bessel functions unexpanded, however, yields
ultraviolet-convergent results at finite time within the
second-order Dyson approximation.
This has the same structure as the resummation of the leading
ultraviolet-sensitive terms through Bessel functions, which
improves the ultraviolet behavior of the glasma proper-time
expansion~\cite{Fujii:2008km}.

\section{Summary}
\label{sec:summary}
We have formulated the time evolution of the density matrix of a $c\bar c$ pair in the glasma to the second order in the Dyson series and studied the color randomization of the pair within this formulation. Our numerical result provides the singlet-to-octet transition probability and suggests more moderate singlet suppression than that from the semiclassical framework in the prior work~\cite{Oliva:2024Melting}. Future work should relax simplifying assumptions, including linearization and transverse spatial homogeneity, to compare the two frameworks under matched conditions.

\section*{Acknowledgments}
This work is supported by the National Natural Science Foundation of China (NSFC) under grant numbers W2433010 and W2532002.

\section*{Declaration of generative AI and AI-assisted technologies
in the manuscript preparation process}
During the preparation of this manuscript, the authors used
ChatGPT (OpenAI) to assist with drafting and revising the text.
After using this tool, the authors reviewed and edited the content
as needed and take full responsibility for the content of the
published article.

\bibliographystyle{elsarticle-num}
\bibliography{references_xqcd}

@article{Avramescu:2024xts,
    author = {Avramescu, Dana and Greco, Vincenzo and Lappi, Tuomas and M{\"a}ntysaari, Heikki and M{\"u}ller, David},
    title = "{Heavy-Flavor Angular Correlations as a Direct Probe of the Glasma}",
    eprint = "2409.10565",
    archivePrefix = "arXiv",
    primaryClass = "hep-ph",
    doi = "10.1103/PhysRevLett.134.172301",
    journal = "Phys. Rev. Lett.",
    volume = "134",
    number = "17",
    pages = "172301",
    year = "2025"
}

@article{Kawanai:2015tga,
    author = "Kawanai, Taichi and Sasaki, Shoichi",
    title = "{Potential description of charmonium and charmed-strange mesons from lattice QCD}",
    eprint = "1508.02178",
    archivePrefix = "arXiv",
    primaryClass = "hep-lat",
    doi = "10.1103/PhysRevD.92.094503",
    journal = "Phys. Rev. D",
    volume = "92",
    number = "9",
    pages = "094503",
    year = "2015"
}

@article{Li:2021cla,
    author = "Li, Ming and Skokov, Vladimir V.",
    title = "{First saturation correction in high energy proton-nucleus collisions. Part I. Time evolution of classical Yang-Mills fields beyond leading order}",
    eprint = "2102.01594",
    archivePrefix = "arXiv",
    primaryClass = "hep-ph",
    doi = "10.1007/JHEP06(2021)140",
    journal = "JHEP",
    volume = "06",
    pages = "140",
    year = "2021"
}

@article{Oliva:2024Melting,
    author = "Oliva, Lucia and Parisi, Gabriele and Greco, Vincenzo and Ruggieri, Marco",
    title = "{Melting of $c\bar c$ and $b\bar b$ pairs in the pre-equilibrium stage of proton-nucleus collisions at the Large Hadron Collider}",
    eprint = "2412.07967",
    archivePrefix = "arXiv",
    primaryClass = "hep-ph",
    doi = "10.1103/nc3z-vns9",
    journal = "Phys. Rev. D",
    volume = "112",
    number = "1",
    pages = "014008",
    year = "2025"
}

@article{Fukushima:2007dy,
    author = "Fukushima, Kenji and Hidaka, Yoshimasa",
    title = "{Light projectile scattering off the color glass condensate}",
    eprint = "0704.2806",
    archivePrefix = "arXiv",
    primaryClass = "hep-ph",
    doi = "10.1088/1126-6708/2007/06/040",
    journal = "JHEP",
    volume = "06",
    pages = "040",
    year = "2007"
}

@article{Dumitru:2001ux,
    author = "Dumitru, Adrian and McLerran, Larry D.",
    title = "{How protons shatter colored glass}",
    eprint = "hep-ph/0105268",
    archivePrefix = "arXiv",
    reportNumber = "CU-TP-1018, BNL-NT-01-10",
    doi = "10.1016/S0375-9474(01)01301-X",
    journal = "Nucl. Phys. A",
    volume = "700",
    pages = "492--508",
    year = "2002"
}

@article{McLerran:1993ni,
    author = "McLerran, Larry D. and Venugopalan, Raju",
    title = "{Computing quark and gluon distribution functions for very large nuclei}",
    eprint = "hep-ph/9309289",
    archivePrefix = "arXiv",
    reportNumber = "TPI-MINN-93-44-T, NUC-MINN-93-24-T, HEP-UMN-TH-1220-93",
    doi = "10.1103/PhysRevD.49.2233",
    journal = "Phys. Rev. D",
    volume = "49",
    pages = "2233--2241",
    year = "1994"
}

@article{Fujii:2008km,
    author = "Fujii, Hirotsugu and Fukushima, Kenji and Hidaka, Yoshimasa",
    title = "{Initial energy density and gluon distribution from the Glasma in heavy-ion collisions}",
    eprint = "0811.0437",
    archivePrefix = "arXiv",
    primaryClass = "hep-ph",
    reportNumber = "YITP-08-51, UT-KOMABA-08-17, RBRC-761",
    doi = "10.1103/PhysRevC.79.024909",
    journal = "Phys. Rev. C",
    volume = "79",
    pages = "024909",
    year = "2009"
}
\end{document}